\documentclass[conference]{IEEEtran}
\IEEEoverridecommandlockouts

\usepackage{cite}
\usepackage{amsmath,amssymb,amsfonts}
\usepackage{graphicx}
\usepackage{textcomp}
\usepackage{xcolor}
\usepackage{booktabs}
\usepackage{multirow}
\usepackage{array}
\usepackage{url}
\usepackage{enumitem}
\usepackage{algorithm}
\usepackage{algorithmic}

\usepackage[caption=false,font=footnotesize]{subfig}

\title{Cross-Layer Graph-RL Uplink Routing with Decentralized Slot Leasing for UAV-UGV Meshes}
\label{key}

\author{\IEEEauthorblockN{Kejie Ni$^{\dagger}$, Jingqing Wang$^{\dagger}$, and Wenchi Cheng$^{\dagger}$}~\\[0.05cm]

\IEEEauthorblockA{$^{\dagger}$Xidian University, Xi'an, China\\
E-mail: \{\emph{kjni@stu.xidian.edu.cn}, \emph{jqwangxd@xidian.edu.cn}, \emph{wccheng@xidian.edu.cn}\}}

\thanks{This work was supported in part by the National Key R\&D Program of China under Grant 2024YFC3016000, in part by the National Natural Science Foundation of China (No. 62341132), and in part by the Shaanxi Province Postdoctoral Research Funding Project (Grant No. 2024BSHSDZZ113).}}

\begin{document}
\maketitle

\begin{abstract}
	Reliable closed-loop communication is challenging in heterogeneous meshes of
	unmanned aerial vehicles (UAVs) and unmanned ground vehicles (UGVs) centered
	on a ground control station (GCS), where high mobility, variable local topology,
	heterogeneous link conditions, and limited medium-access opportunities jointly
	affect packet delivery. In such networks, uplink (UL) packets report node status to
	the GCS, while successful UL forwarding establishes a reverse path for subsequent downlink (DL) control.
	A suitable relay therefore needs not only a reliable forwarding link but also timely transmission opportunities to continue carrying the UL flow.
	To address this problem, this paper proposes a cross-layer graph
	reinforcement learning framework with Flow-Coupled Decentralized Slot Leasing
	(FCDSL). At the network layer, a graph neural network (GNN)-based proximal
	policy optimization (PPO) policy selects the next hop from the current local
	neighborhood. At the medium-access control (MAC) layer, FCDSL grants future
	time-division multiple access (TDMA) slot credits to the selected relay, thereby reallocating near-future transmission opportunities to relays carrying active UL flows.
	Simulation results show that the graph routing
	policy improves UL delivery reliability compared with conventional routing
	baselines. Furthermore, FCDSL substantially reduces the delay caused by fixed
	slot scheduling and approaches the performance of a centralized oracle using only decentralized information.
\end{abstract}

\begin{IEEEkeywords}
	Heterogeneous mobile mesh networks, uplink routing, graph neural network (GNN), proximal policy optimization (PPO), decentralized slot leasing.
\end{IEEEkeywords}

\section{Introduction}

Unmanned aerial vehicle (UAV)-assisted wireless networks have emerged as a
promising solution for emergency response and disaster rescue, owing to their
rapid deployability and ability to restore or extend connectivity when
terrestrial communication infrastructure is disrupted~\cite{uavCivilSurvey,uavEmergencyResource}.
In practical rescue missions, UAVs may further cooperate with unmanned ground vehicles (UGVs)
and other mobile platforms, forming a heterogeneous aerial-ground mesh, in which status and telemetry
packets from distributed nodes are forwarded to a ground control station (GCS) over multi-hop wireless links.
In such distributed settings,
mobile ad hoc networks (MANETs) and flying ad hoc networks (FANETs) provide natural communication paradigms for
infrastructure-light networking~\cite{fanetSurvey}. Nevertheless, meeting the stringent delay
and reliability requirements of such mission-critical networks~\cite{emergencyUAVQoS} remains
challenging because node mobility, heterogeneous air-to-air, air-to-ground, and ground-to-ground links,
relay congestion, and limited medium-access opportunities jointly shape the end-to-end
forwarding process. Therefore, reliable uplink (UL) forwarding in such networks hinges on
both selecting suitable next-hop relays under rapidly changing topology and providing those relays
with sufficient transmission opportunities to sustain the forwarded traffic.


Existing routing studies have developed progressively from topology- and
geography-based protocols to learning-enabled adaptive forwarding. Conventional
topology-based routing can incur substantial route-maintenance overhead and
suffer from stale path information under high mobility, while geographic routing
schemes such as GPSR~\cite{gpsr} avoid maintaining global routes by making local
forwarding decisions based primarily on node locations. However, purely
geometric decisions do not explicitly account for time-varying link quality,
relay congestion, or heterogeneous node capabilities. To improve adaptability,
Q-learning-based schemes such as QGeo~\cite{qgeo}, QMR~\cite{qmr}, and QFAGR~\cite{qfagr} incorporate
local network observations into next-hop selection, while ICRA~\cite{icra} further
exploits reinforcement learning for UAV routing and clustering. More recently,
deep reinforcement learning methods~\cite{maHeadNet}, including DRL-FIR~\cite{drlfir} and
PARouting~\cite{parouting}, have been developed to capture richer network dynamics, and
GNNPPOR~\cite{gnnppor} combines graph neural networks with proximal policy optimization
to exploit the graph-structured topology of FANETs.
Despite these advances, existing methods largely focus on which relay should receive a packet,
while leaving the transmission opportunities at the medium-access control (MAC) layer of that relay
unchanged after the forwarding decision. This separation can create a cross-layer bottleneck:
a relay that is favorable from the routing perspective may still be unable to promptly forward newly
received traffic because it lacks sufficient near-future time-division multiple access (TDMA) slots.

Motivated by this cross-layer mismatch, in this paper, we study cross-layer routing and scheduling for GCS-centered heterogeneous UAV-UGV meshes.
The UL route is constructed hop by hop through packet-level next-hop decisions rather than
predetermined as an end-to-end route. Once a UL packet reaches the GCS, the recorded forwarding sequence
is reused as the reverse path for the corresponding downlink (DL) response.
In a TDMA network, selecting a suitable relay alone is insufficient if that
relay lacks future transmission opportunities to continue forwarding queued
traffic. To address this issue, the proposed framework comprises two coupled
modules. At the network layer, a graph neural network (GNN)-based proximal
policy optimization (PPO) forwarding policy models the GCS, the current
forwarding node, and its reachable neighbors as a dynamic local graph, enabling
next-hop selection without fixed-size neighbor padding or truncation. At the
MAC layer, Flow-Coupled Decentralized Slot Leasing (FCDSL) grants future TDMA
slot credits to the selected relay, thereby
explicitly coupling packet-level relay selection with future transmission
opportunities.
The main contributions are summarized as follows:

\begin{enumerate}
    \item We formulate packet-driven UL forwarding for GCS-centered heterogeneous UAV-UGV meshes,
	where successive local forwarding decisions construct the UL route and simultaneously establish
	the reverse path used for subsequent DL control.

    \item We develop a GNN-PPO forwarding framework with FCDSL that couples
    relay selection over dynamic local graphs with decentralized leasing of future
    TDMA slot credits.

    \item Simulations show improved UL delivery reliability over conventional
    routing baselines, while FCDSL reduces the delivery-reliability and delay gaps between fixed TDMA scheduling
	and a centralized oracle without requiring global scheduling information.
\end{enumerate}


\section{System Model}
\begin{figure}[!t]
	\centering
	\IfFileExists{system_model.png}{%
		\includegraphics[width=\linewidth]{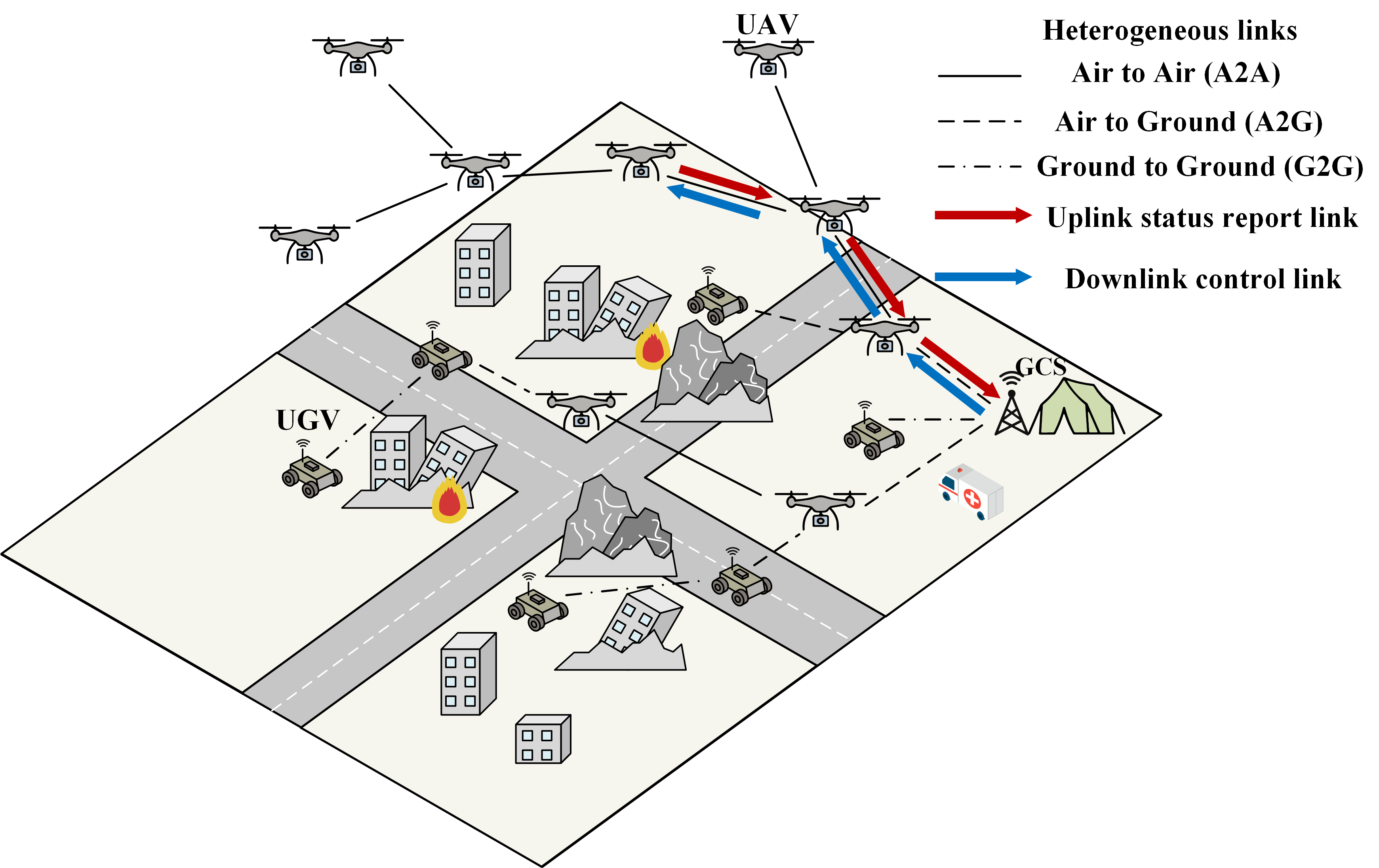}%
	}{%
		\fbox{\parbox[c][1.35in][c]{0.92\linewidth}{\centering Placeholder for \texttt{system\_model.png}}}%
	}
	\caption{Heterogeneous UAV-UGV mesh with UL reporting to the GCS and reverse-path DL control.}
	\label{fig:system_model}
\end{figure}
\subsection{Network and Traffic Model}
We consider a heterogeneous mobile mesh network consisting of one GCS,
a set of aerial nodes $\mathcal{V}^{\mathrm{air}}$ such as UAVs, and a set
of ground mobile nodes $\mathcal{V}^{\mathrm{grd}}$ such as UGVs. The node set is defined as
\begin{equation}
	\mathcal{V}=\{g\}\cup \mathcal{V}^{\mathrm{air}}\cup \mathcal{V}^{\mathrm{grd}},
\end{equation}
where $g$ denotes the GCS.

The network contains three types of wireless links. Air-to-air (A2A) links
connect two aerial nodes, air-to-ground (A2G) links connect aerial and ground
nodes, and ground-to-ground (G2G) links connect two ground nodes. These link
types have different communication characteristics because of differences in altitude,
propagation conditions, and platform capabilities. We denote their nominal
communication ranges by $R_{\mathrm{A2A}}$, $R_{\mathrm{A2G}}$, and
$R_{\mathrm{G2G}}$, respectively.


Fig.~\ref{fig:system_model} illustrates the considered system, in which mobile nodes
send UL status packets to the GCS over multi-hop paths. After successful UL
delivery, the GCS returns a DL control or response packet along the recorded
reverse path. Consequently, GNN-PPO is responsible only for UL forwarding, while
the successful UL path also supports the corresponding DL response.



\subsection{Local Neighbor Information Acquisition}

The proposed forwarding policy relies only on local observations. Each node
maintains a one-hop neighbor table through passive listening and periodic
status packets. Node identity, platform type, position, velocity, and neighbor
queue status are obtained from packet headers or status reports. Link
quality is measured locally from the received signal-to-noise ratio (SNR), whereas the node's own queue
state is directly available. Therefore, the graph state used by GNN-PPO is
constructed from local measurements and recently advertised neighbor
information rather than global topology knowledge. The required state exchange
is limited to periodic local updates of position, velocity, and queue status,
while passive measurements and overhearing reuse ongoing transmissions and
avoid network-wide topology dissemination.

\subsection{TDMA Frame Structure}
We adopt a TDMA-based MAC layer. In dense and mobile UAV networks,
carrier-sense multiple access (CSMA) can suffer from hidden terminals, repeated backoffs and bursts of collisions
under multi-hop interference. TDMA provides deterministic transmission
opportunities and avoids contention during scheduled transmissions.

Time is divided into frames. Each frame contains one beacon slot, multiple GCS slots,
and one node slot for each mobile node. The default fixed frame is
\begin{equation}
    \mathrm{Frame} =
    [\mathrm{Beacon}_0,\mathrm{GCS}_1,\ldots,\mathrm{GCS}_M,
    \mathrm{Node}_1,\ldots,\mathrm{Node}_N],
\end{equation}
where $M$ is the number of GCS slots and $N$ is the number of mobile nodes. In the
default fixed schedule, the slot ownership is determined by this frame template. Although this fixed
schedule is simple and decentralized, it fails to adapt to dynamic relay hotspots.
This limitation motivates the slot-leasing mechanism introduced in
Section~\ref{subsec:dpsl}.

\section{Proposed Cross-Layer Routing Framework}

\subsection{Packet-Driven MDP Formulation}

We formulate UL next-hop forwarding as a packet-driven Markov decision process (MDP).
Each decision is triggered when a UL packet arrives at the current forwarding node $i$.
Specifically, the agent selects one next-hop relay from the currently reachable neighbor set.

\subsubsection{State}
The state is a local graph observed by node $i$ and constructed from the neighbor
table described in the system model:
\begin{equation}
	s_t=\mathcal{G}_t=(\mathcal{U}_t,\mathcal{E}_t).
\end{equation}


The graph contains the target GCS, the current forwarding node, and its
reachable one-hop neighbors, denoted by $\mathcal{N}_i(t)$. For each graph
node $u$, the node feature is
\begin{equation}
    \mathbf{x}_u=[d_u,q_u,p_u,r_u],
\end{equation}
where $d_u$, $q_u$, $p_u$, and $r_u$ denote the normalized GCS distance,
queue occupancy, platform type (GCS/aerial/ground), and structural role
(target/self/neighbor), respectively. For each edge $(u,v)$,
\begin{equation}
    \mathbf{e}_{uv}=[\gamma_{uv},\ell_{uv},t_{uv},s_{uv}],
\end{equation}
where $\gamma_{uv}$, $\ell_{uv}$, $t_{uv}$, and $s_{uv}$ denote the normalized
SNR, link distance, link type (A2A/A2G/G2G), and structural role, respectively.

\subsubsection{Action and Transition}
The action is the selected next-hop neighbor:
\begin{equation}
	a_t \in \mathcal{N}_i(t).
\end{equation}
After node $i$ selects $a_t$, the packet is forwarded to the selected neighbor. If
the packet is successfully received by that neighbor, the next graph state is constructed around
the new forwarding node. Once the packet reaches the GCS or is dropped, the packet trajectory
terminates. Therefore, the transition is determined by packet forwarding, wireless link
behavior, queue dynamics, and node mobility.

\subsubsection{Reward Design}

The reward is a compact packet-level forwarding signal that combines
hop-level progress shaping with terminal delivery feedback. For a UL packet, let
$v_t$ denote the current forwarding node and $v_{t+1}$ denote the selected next
hop. The immediate reward is defined as
\begin{equation}
	r_t =
	\begin{cases}
		R_{\mathrm{succ}}
		-\lambda_d \tilde{d}_{\mathrm{e2e}}
		-\lambda_h \tilde{h}_{\mathrm{e2e}},
		&
		\begin{aligned}[t]
			& v_{t+1}=g,\\[-0.5mm]
			& \text{\itshape packet delivered},
		\end{aligned}
		\\[3mm]
		-R_{\mathrm{drop}},
		&
		\text{\itshape packet dropped},
		\\[2mm]
		w_p(\phi_{t+1}-\phi_t)-w_q q_{t+1}+c_s,
		&
		\text{\itshape otherwise},
	\end{cases}
	\label{eq:reward}
\end{equation}
where
\begin{equation}
	\phi_t=-\frac{d_t}{D_{\max}},
\end{equation}
$g$ denotes the GCS, $d_t$ is the distance from the current forwarding node
to the GCS, and $D_{\max}$ is a normalization constant. The term
$\phi_{t+1}-\phi_t$ measures forwarding progress towards the GCS. The variable
$q_{t+1}$ is the normalized queue occupancy of the selected next hop, and
$c_s<0$ is a small hop penalty. The parameters $w_p$ and $w_q$ control the
relative weights of progress and congestion avoidance.

When the selected next hop is the GCS and the packet is successfully delivered,
the agent receives a positive delivery reward while being penalized by the
normalized end-to-end delay $\tilde{d}_{\mathrm{e2e}}$ and hop count
$\tilde{h}_{\mathrm{e2e}}$. By contrast, when the packet is dropped at the selected next hop,
a unified drop penalty is applied. Otherwise, the reward provides hop-level
shaping by encouraging progress towards the GCS, discouraging congested relays,
and penalizing unnecessary forwarding steps.

\subsubsection{Objective}

The objective of the forwarding policy is to maximize the expected cumulative return of uplink packets:
\begin{equation}
	\max_{\pi}
	\mathbb{E}_{\pi}
	\left[
	\sum_{t=0}^{T}
	\gamma^t r_t
	\right],
	\label{eq:objective}
\end{equation}
where $\pi$ is the next-hop forwarding policy, $\gamma$ is the discount factor, and $T$ denotes the packet-level trajectory length.

\subsection{GNN-Based PPO Forwarding Policy}
The next-hop decision depends on both node attributes and link attributes in the local
neighborhood. A fixed-dimensional vector policy is not well suited to this setting because the number
and order of neighbors change with mobility. Moreover, it requires padding or truncation,
which may hide useful relay candidates or introduce artificial inputs. We therefore use
a GNN-based actor-critic policy to process the local graph state $s_t=\mathcal{G}_t$. The GNN
applies shared message passing over the local forwarding graph, which provides a
permutation-invariant representation of candidate relays and allows the policy to jointly
use distance, queue, platform type, link quality, and structural role information.

Let $\mathbf{h}_{\mathrm{self}}$ denote the embedding of the current forwarding node, and let $\mathbf{h}_j$ denote the embedding of candidate neighbor $j\in\mathcal{N}_i(t)$. The actor evaluates each candidate neighbor by combining its embedding with the self-node embedding:
\begin{equation}
	z_j=f_{\mathrm{actor}}([\mathbf{h}_j\Vert\mathbf{h}_{\mathrm{self}}]),
\end{equation}
where $z_j$ is the forwarding score of neighbor $j$. The next-hop forwarding policy is obtained by
applying a softmax to the scores of all currently reachable neighbors:
\begin{equation}
	\pi_{\theta}(a_t=j\mid s_t)=
	\frac{\exp(z_j)}
	{\sum_{k\in\mathcal{N}_i(t)}\exp(z_k)}.
	\label{eq:gnn_policy}
\end{equation}
The critic estimates the value of the current graph state from the self-node embedding:
\begin{equation}
	V_{\omega}(s_t)=f_{\mathrm{critic}}(\mathbf{h}_{\mathrm{self}}).
\end{equation}

The policy is trained using PPO~\cite{ppo}. 
Each uplink packet induces a packet-level trajectory composed of consecutive graph observations,
next-hop decisions, and rewards generated by hop-level forwarding feedback and terminal delivery/drop events. 
Advantages are computed using generalized advantage estimation (GAE)~\cite{gae},
and the actor-critic network is updated with the standard clipped PPO objective together with
a value loss and an entropy regularization term.

This design is well suited to mobile mesh forwarding because the actor scores only the currently
available neighbors in $\mathcal{N}_i(t)$. Therefore, the policy naturally supports a variable
number of candidate next hops and does not require a fixed maximum neighbor count, zero padding,
or neighbor truncation.

\subsection{Flow-Coupled Decentralized Slot Leasing}
\label{subsec:dpsl}

The graph routing policy selects the next-hop neighbor for each uplink packet from the
current node's reachable neighbor set. FCDSL then addresses a complementary but coupled
issue: whether the selected next hop has sufficient future TDMA opportunities to continue
forwarding queued traffic. Since FCDSL is triggered by the same UL forwarding event, next-hop
selection and slot leasing are coupled through packet forwarding. Importantly, this coupling
is realized without centralized scheduling: each node uses only its local queue state and
locally available information about the selected next hop.

When node $i$ forwards a UL packet to next hop $j$, node $i$ transfers future slot credits to $j$:
\begin{equation}
	i\!\to\!j\;\text{packet forwarding}
	\Rightarrow
	i\!\to\!j\;\text{slot credit grant}.
\end{equation}

Each future TDMA slot is represented by a transferable asset $a$ with frame index $k_a$,
current overlay holder $h_a$, and regrant depth $\ell_a$.
Let $W_i(t,H)$ denote the wallet of future slot assets held by node $i$
over the next $H$ frames:
\begin{equation}
W_i(t,H)=\{a \mid h_a=i,\; k_a\in[t+1,t+H]\}.
\end{equation}

Before granting slots to the next hop, node $i$ reserves sufficient capacity for its own immediate transmission demand.
Let $q_i(t)$ denote the local queue backlog. Let $B_i^{\mathrm{cur}}(t)$ denote the number of
still-available slots of node $i$ in the current frame. The number of future slots reserved for local use is
\begin{equation}
	b_i(t)=
	\min\left(
	\max(0,q_i(t)+\epsilon-B_i^{\mathrm{cur}}(t)),
	|W_i(t,H)|
	\right),
\end{equation}
where $\epsilon$ is a small reserve margin. The earliest $b_i(t)$ assets in the wallet
are kept by node $i$. Only the remaining assets are grantable.

The number of credits granted to the next hop is based on the estimated remaining
transmission cost from the selected relay to the GCS. The credit value approximates
how many future transmission opportunities the selected relay may need to support the
current uplink flow and other queued packets along the same forwarding direction. If
the relay is close enough to reach the GCS, one credit is sufficient. Otherwise,
additional credits are assigned according to the remaining distance and the conservative
communication range. 

Let $d_j$ be the distance between node $j$ and the GCS. FCDSL uses a conservative
discount factor $\eta\in(0,1]$ when estimating the remaining forwarding cost. If node $j$
is the GCS, no credit is granted:
\begin{equation}
	c_j=0.
\end{equation}
If node $j$ is an aerial node, the credit is
\begin{equation}
	c_j=
	\begin{cases}
		1, & d_j\le \eta R_{\mathrm{A2G}},\\
		1+\left\lceil
		\dfrac{d_j-\eta R_{\mathrm{A2G}}}{\eta R_{\mathrm{A2A}}}
		\right\rceil, & d_j> \eta R_{\mathrm{A2G}}.
	\end{cases}
\end{equation}
If node $j$ is a ground node, the same rule uses the discounted G2G range:
\begin{equation}
	c_j=
	\begin{cases}
		1, & d_j\le \eta R_{\mathrm{G2G}},\\
		1+\left\lceil
		\dfrac{d_j-\eta R_{\mathrm{G2G}}}{\eta R_{\mathrm{G2G}}}
		\right\rceil, & d_j> \eta R_{\mathrm{G2G}}.
	\end{cases}
\end{equation}
The credit demand is capped as
\begin{equation}
	C_{i\rightarrow j}(t)=\min(c_j,C_{\max}).
\end{equation}

Let $W_i^{\mathrm{grant}}(t)$ denote the grantable subset of $W_i(t,H)$ after reserving the earliest $b_i(t)$ slots for local use and depth filtering. The number of transferred slots is

\begin{equation}
	G_{i\rightarrow j}(t)=
	\min(C_{i\rightarrow j}(t),|W_i^{\mathrm{grant}}(t)|).
\end{equation}
For each transferred asset $a$, the overlay holder and depth are updated as
\begin{equation}
	h_a\leftarrow j,\qquad \ell_a\leftarrow \ell_a+1.\label{eq:asset_update}
\end{equation}
The original owner in the fixed TDMA frame remains unchanged.
Assets whose regrant depth exceeds $L_{\max}$ are not eligible for further transfer.

Accordingly, FCDSL operates as a node-level wallet transfer mechanism.
A slot granted from node $i$ to node $j$ becomes part of $j$'s future wallet.
It can be used for any queued transmission demand at $j$. This avoids per-packet
slot reservation while still transferring transmission opportunities to active relay flows.

\begin{algorithm}[!h]
	\caption{Packet-Driven Routing and Slot Leasing}
	\label{alg:fcsl}
	\footnotesize
	\begin{algorithmic}[1]
		\STATE Node $i$ receives or holds a UL packet.
		\STATE Build local graph $\mathcal{G}_t$ from the neighbor table.
		\STATE Select next hop $j$ using the GNN-PPO policy.
		\STATE Forward the packet from $i$ to $j$ and record the reverse path entry.
		\STATE Compute the local slot reservation $b_i(t)$ from queue backlog and current-frame slots.
		\STATE Estimate credit demand $C_{i\rightarrow j}(t)$ from the distance between $j$ and the GCS.
		\STATE Form $W_i^{\mathrm{grant}}(t)$ after local reservation and depth filtering.
		\STATE Grant $G_{i\rightarrow j}(t)=\min(C_{i\rightarrow j}(t),|W_i^{\mathrm{grant}}(t)|)$ future slot assets to $j$.
		\STATE Update the holder and depth of each granted asset according to \eqref{eq:asset_update}.
		\STATE If the packet is delivered or dropped, finalize the trajectory and compute reward.
	\end{algorithmic}
\end{algorithm}

Algorithm~\ref{alg:fcsl} summarizes the complete procedure. The GNN-PPO policy
first selects the next hop from the local graph, which determines the relay that will carry
the UL packet next. FCDSL then grants future TDMA slot assets to the selected relay
according to local reservation, credit demand, and grantable supply. In this way,
graph-based routing solves the relay selection problem, while decentralized slot
leasing provides future transmission opportunities for the selected relay.

\section{Simulation Results and Analysis}

We evaluate the proposed framework using an ns-3 and ns3-ai based simulation platform.
Mobile nodes periodically generate UL packets destined for the GCS, while corresponding DL packets
return along the reverse paths established by successful UL forwarding. For a fair comparison,
all schemes use the same mobility,
traffic, queue, and TDMA settings, and each data point is averaged over 10 independent runs.
The main parameters are summarized in Table~\ref{tab:sim_params}.

\begin{table}[!h]
	\centering
	\caption{Simulation Parameters}
	\label{tab:sim_params}
	\scriptsize
	\renewcommand{\arraystretch}{1.02}
	\begin{tabular}{|p{0.3\columnwidth}|p{0.6\columnwidth}|}
		\hline
		\textbf{Parameter} & \textbf{Value} \\
		\hline
		Compared schemes & GPSR, QFAGR, GNN-PPO; fixed scheduling, FCDSL, centralized oracle \\
		\hline
		Network size & Area: $600 \times 600 \times 70~\mathrm{m}^3$; UAV: $20$--$90$; UGV: $0/10$ \\
		\hline
		Mobility & Random waypoint; UAV: $10$--$50$ m/s; UGV: $5$ m/s \\
		\hline
		Link model & Friis with extra loss: A2A $0$ dB, A2G $3$ dB, G2G $6$ dB \\
		\hline
		Range & A2A: $200$ m; A2G: $180$ m; G2G: $160$ m \\
		\hline
		TDMA setting & Slot duration: $0.2$ ms \\
		\hline
		Traffic setting & Packet size: $64$ bytes; UL period: $125$ ms \\
		\hline
		Queue model & Finite relay queue with packet sojourn timeout \\
		\hline
	\end{tabular}
\end{table}


We separately evaluate forwarding and scheduling. The forwarding study fixes the
scheduler and tests GNN-PPO relay selection under mobility, while the scheduling
study fixes the policy as GNN-PPO and tests whether FCDSL helps active relays.
The number of UAVs is also varied to study density effects.

\begin{figure}[t]
	\centering
	\subfloat[UL PDR.]{
		\includegraphics[width=0.75\columnwidth]{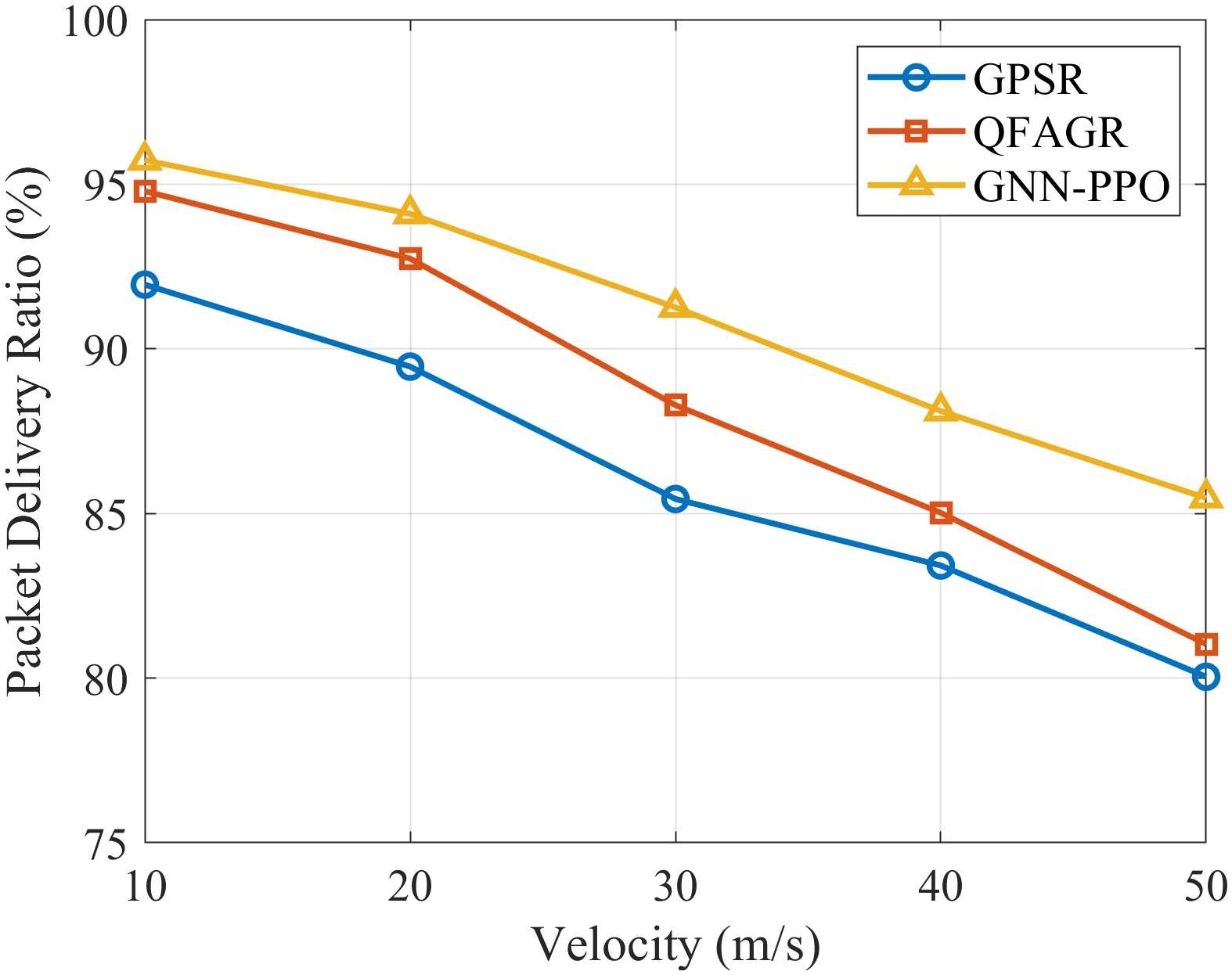}
		\label{fig:velocity_pdr}
	}
	\\
	\vspace{-2mm}
	
	\subfloat[Average E2E delay of successfully delivered UL packets.]{
		\includegraphics[width=0.75\columnwidth]{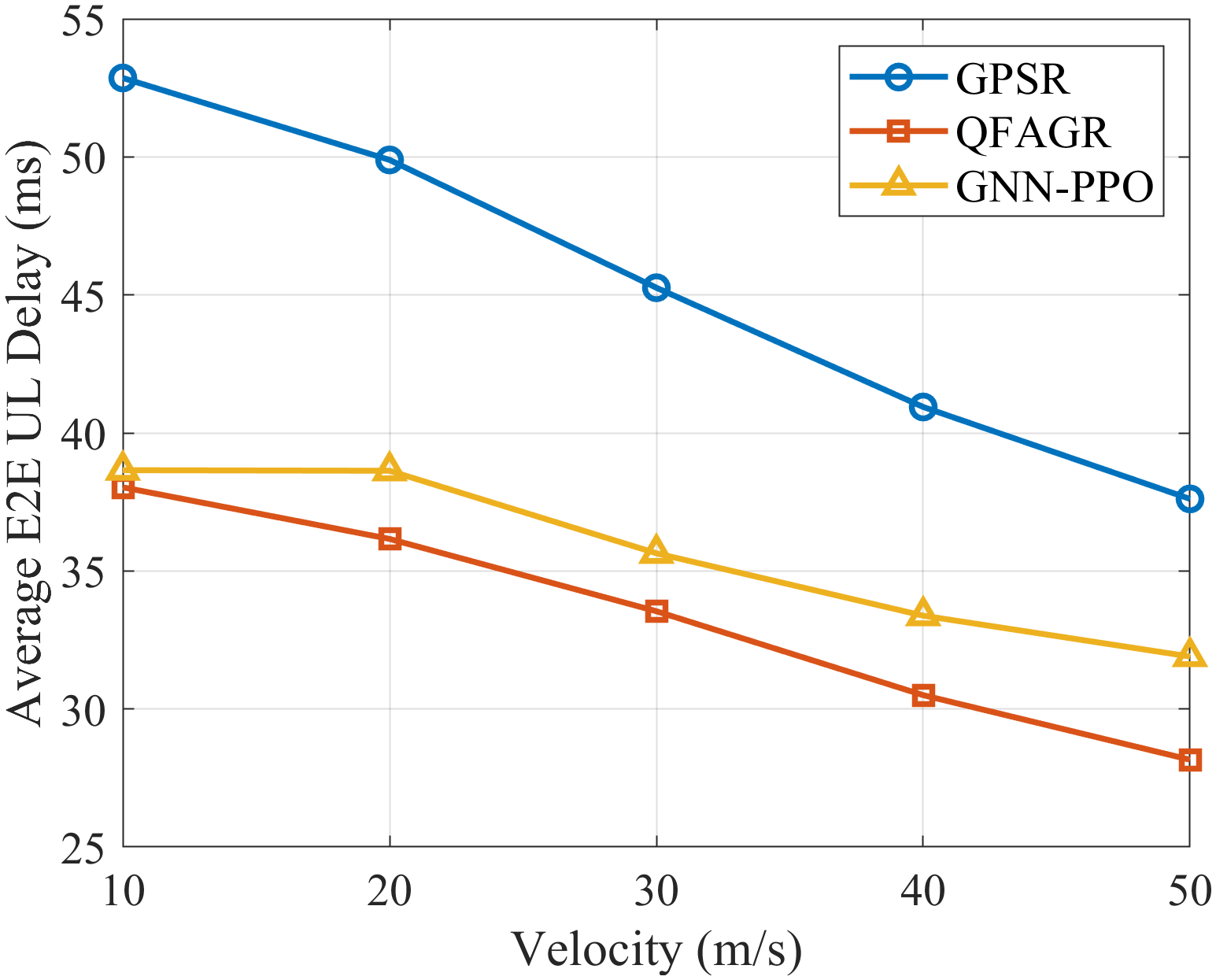}
		\label{fig:velocity_delay}
	}
	\caption{Impact of UAV mobility on routing performance.}
	\label{fig:velocity_perf}
\end{figure}
\begin{figure}[t]
	\centering
	\IfFileExists{PDR2.png}{%
		\includegraphics[width=0.75\linewidth]{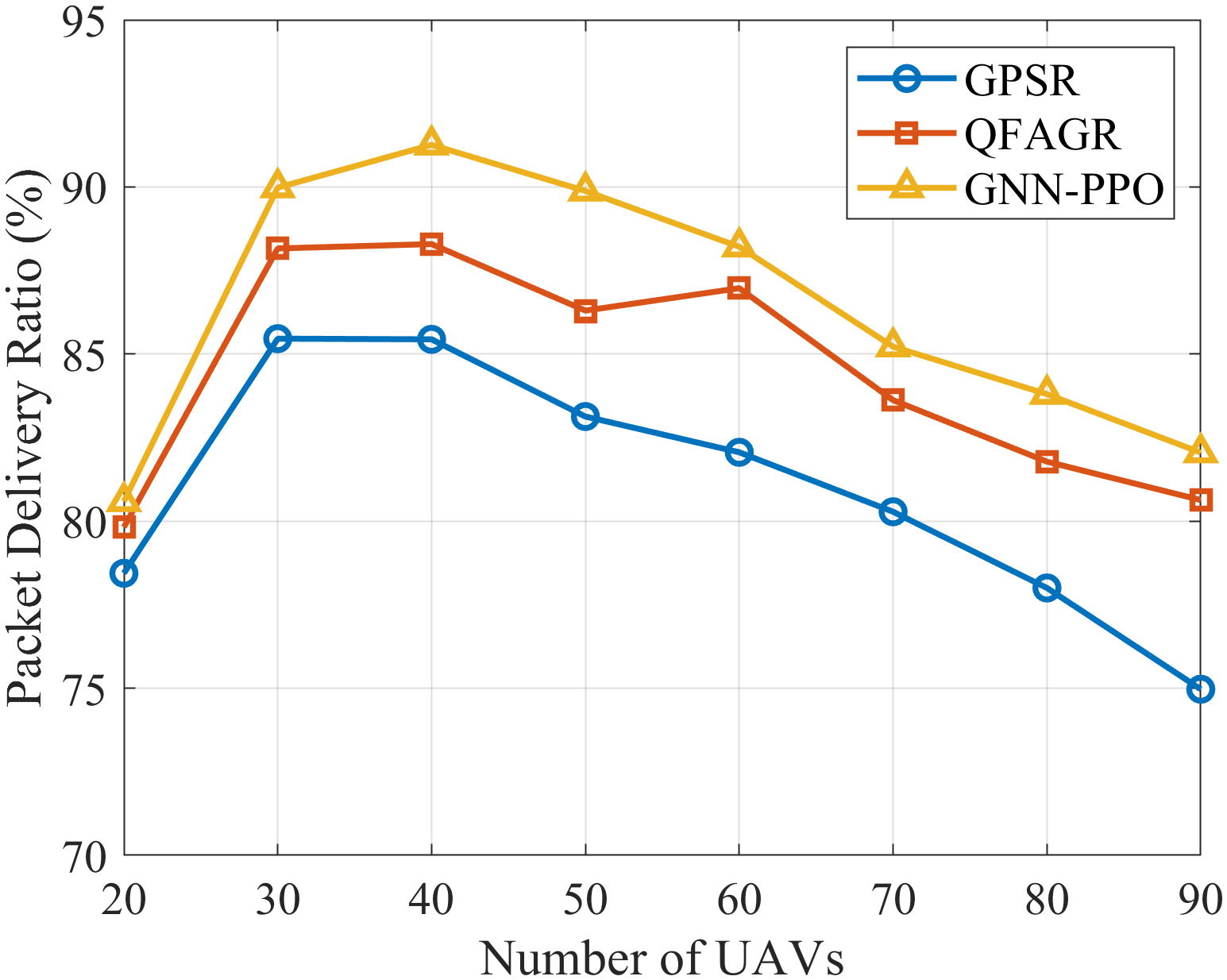}%
	}{%
		\fbox{\parbox[c][1.2in][c]{0.70\linewidth}{\centering Placeholder for \texttt{PDR2.png}}}%
	}
	\caption{UL PDR comparison under different numbers of UAVs.}
	\label{fig:number_pdr}
\end{figure}

Fig.~\ref{fig:velocity_perf} shows the impact of UAV mobility on uplink forwarding.
As shown in Fig.~\ref{fig:velocity_perf}(a), the UL packet delivery ratio (PDR)
of all schemes decreases with UAV velocity, since higher mobility causes more
frequent topology changes and less stable multi-hop forwarding paths. GNN-PPO
consistently achieves the highest PDR, indicating better adaptation to
mobility-induced neighborhood variations than GPSR and QFAGR.
Fig.~\ref{fig:velocity_perf}(b) shows the average end-to-end (E2E) delay of
successfully delivered UL packets, which counterintuitively decreases with
velocity. However, this does not imply improved network latency. Instead, multi-hop packets from edge nodes are more vulnerable to topology changes under high mobility
and more likely to be dropped before delivery. Such dropped packets are excluded from
delay statistics, making the average delay appear lower. Hence, delay must be
interpreted jointly with PDR. GNN-PPO delivers a broader set of uplink packets,
including more challenging multi-hop packets that traverse several relays and
may therefore incur additional queueing and forwarding delay. Consequently,
GNN-PPO's slightly higher delay than QFAGR should be interpreted jointly with its substantially higher PDR.

Fig.~\ref{fig:number_pdr} further examines the effect of network density on UL PDR.
As the UAV density increases, the PDR first improves and then declines,
reflecting the competing effects of enhanced connectivity and increased
network load. In sparse deployments, limited neighbor availability and route
diversity increase the likelihood of link disruptions or temporary network
partitions before packets reach the GCS. Increasing UAV density improves relay
availability and path diversity, thereby enhancing route stability and packet
delivery. However, beyond a certain network density, the resulting increase in
traffic load and relay burden intensifies competition for limited transmission
opportunities. Frequently used relays may consequently experience higher buffer
occupancy and queueing delay, increasing the risk of buffer overflow or packet
timeout. As a result, the connectivity gains are eventually outweighed by
scheduling pressure and congestion, leading to a decline in PDR.

We next evaluate the impact of TDMA scheduling in both a pure aerial mesh and a
heterogeneous aerial-ground mesh. To isolate the scheduling
effect, we fix the forwarding policy as GNN-PPO and vary only the TDMA scheduler. The
compared schemes include fixed slot scheduling, FCDSL, and a centralized oracle
scheduler. The oracle has global queue and topology information and updates the
schedule in every frame, so it is used only as an optimistic upper bound. In practice,
such a design would suffer from state staleness, control overhead, and multi-hop
schedule dissemination delay in highly mobile networks.

\begin{figure}[t]
	\centering
	\subfloat[UL PDR under different scheduling schemes.]{
		\includegraphics[width=0.75\columnwidth]{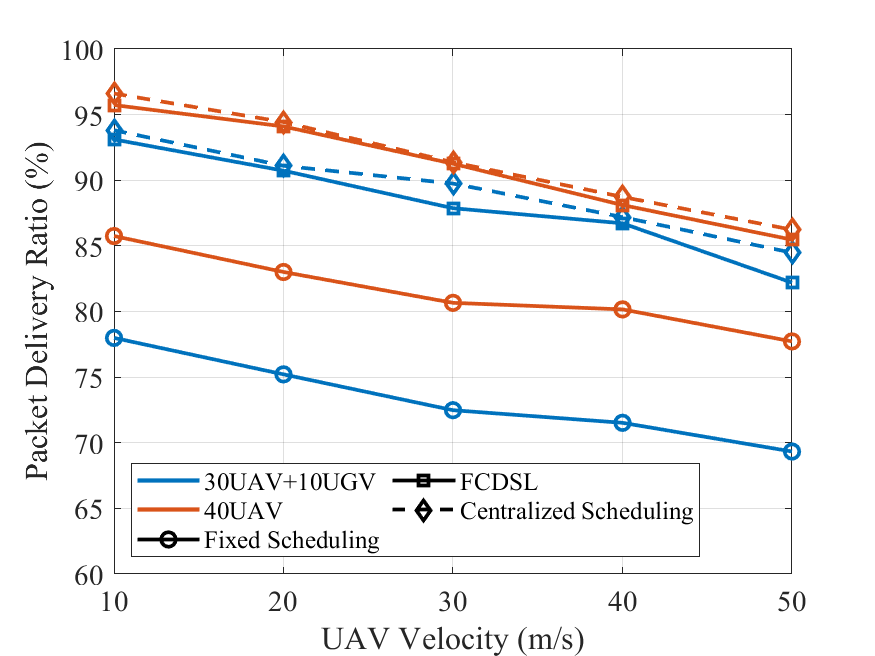}
		\label{fig:scheduling_pdr}
	}
	\vspace{-2mm}
	
	\subfloat[Average E2E UL delay under different scheduling schemes.]{
		\includegraphics[width=0.75\columnwidth]{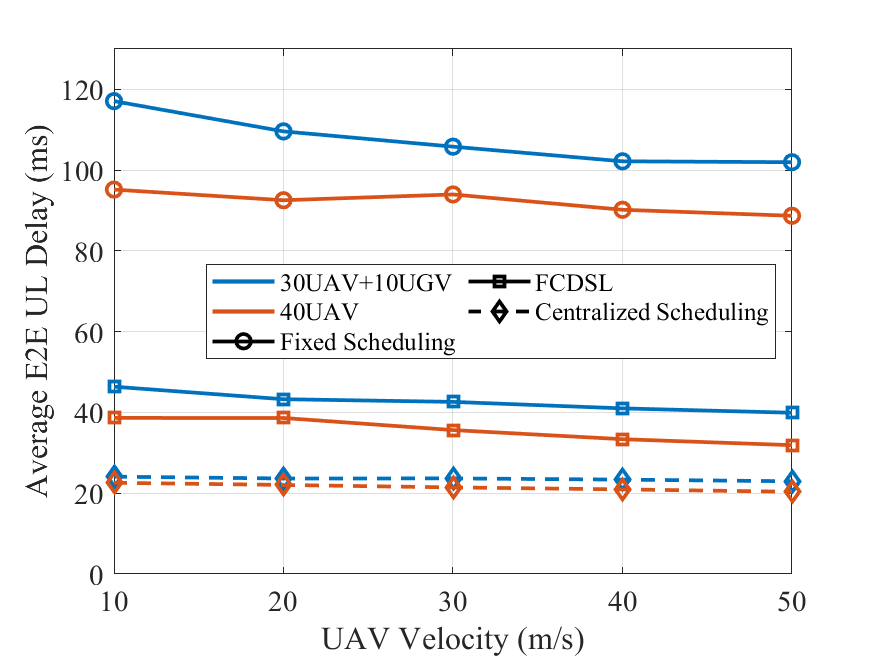}
		\label{fig:scheduling_delay}
	}
	\caption{UL performance under different TDMA scheduling schemes.}
	\label{fig:scheduling_velocity}
\end{figure}

As shown in Fig.~\ref{fig:scheduling_velocity}(a), fixed slot scheduling gives the
lowest UL PDR because static slot ownership cannot adapt to relay load. FCDSL improves
PDR by granting future slot usage rights to relays selected by UL forwarding,
thereby narrowing the gap to the centralized oracle while relying only on local information.

The network composition also has a clear impact on performance. Although the total number
of mobile nodes is the same, the pure aerial mesh usually achieves better delivery
performance because A2A links have higher quality and longer range than A2G and G2G
links. This forms a denser relay graph with more reliable next-hop choices. In contrast,
the heterogeneous aerial-ground mesh contains a larger proportion of shorter-range and lower-quality links,
making forwarding more sensitive to mobility and relay congestion.

Fig.~\ref{fig:scheduling_velocity}(b) shows the average E2E delay of delivered UL
packets. Fixed slot scheduling gives the highest delay because busy relays must wait for
static transmission opportunities. FCDSL reduces queueing time by granting future slots to
relays after they are selected by the routing policy. The centralized oracle gives the
lowest delay by allocating slots with global queue and topology information.

\section{Conclusion}

In this paper, we investigate cross-layer routing and scheduling for GCS-centered heterogeneous
UAV-UGV meshes. A GNN-PPO forwarding policy selects relays from dynamic local
neighborhoods, while FCDSL grants future TDMA slot credits to active UL relays.
Simulation results show improved UL delivery reliability over conventional routing
baselines and reduced scheduling delay relative to fixed slot assignment. Moreover,
FCDSL approaches the performance of a centralized oracle while relying only on local information.
Future work will explore mission-specific mobility traces and bursty traffic,
robustness to imperfect neighbor-state information and synchronization errors,
and joint UL-DL cross-layer adaptation for more complete closed-loop communication.

\section*{Acknowledgement}






We thank Dr. Zelin Yun of SylvanLink for his contributions to designing and implementing
the simulator for UAV swarm regarding communication stack and RL framework,
as well as for his thoughtful advice on scenario design and wireless protocol selection.

\end{document}